\documentclass{article}
\usepackage{graphicx}
\usepackage{hyperref} 
\usepackage[T1]{fontenc}

\usepackage{amsmath, amsthm, amssymb,mathrsfs}
\usepackage{tikz}
\usepackage{subcaption}
\usetikzlibrary{shapes.geometric}
\usetikzlibrary{angles,quotes}
\usetikzlibrary{calc} 
\usetikzlibrary{arrows.meta, positioning}
\usepackage{cleveref}

\usepackage{tcolorbox}
\tcbuselibrary{skins}
\usepackage{dashrule} 
\usepackage{xcolor}
\usepackage{wrapfig}
\usepackage{fullpage}
\usepackage{natbib}

\usepackage{booktabs}
\usepackage{nicematrix}

\newtheorem{theorem}{Theorem}[section]

\newtheorem{conjecture}[theorem]{Conjecture}

\newtheorem{problem}{Problem}[section]

\theoremstyle{remark}

\numberwithin{equation}{section}

\newcommand{\Bcal}{\mathscr{B}}

\newcommand{\Fcal}{\mathscr{F}}
\newcommand{\Gcal}{\mathscr{G}}

\newcommand{\Pcal}{\mathscr{P}}

\newcommand{\Rcal}{\mathscr{R}}

\newcommand{\C}{\mathbb{C}}

\newcommand{\Q}{\mathbb{Q}}
\newcommand{\R}{\mathbb{R}}
\newcommand{\N}{\mathbb{N}}

\title{Computable Functions not Realized by Transformers without CoT}

\author{%
Hector Pasten\footnote{Facultad de Matem\'aticas of the Pontificia Universidad Cat\'olica de Chile, and CENIA; \texttt{hector.pasten@uc.cl}}
\and 
Alexander Kozachinskiy\footnote{CENIA; \texttt{alexander.kozachinskyi@cenia.cl} }
\and 
Cristobal Rojas\footnote{Instituto de Ingenier\'ia Matem\'atica y Computacional of the Pontificia Universidad Cat\'olica de Chile, and  CENIA; \texttt{luis.rojas@uc.cl}}
}

\begin{document}
\maketitle
\begin{abstract}%
The transformer architecture of Vaswani et al. has been extremely successful in applications. On theoretical grounds, P\'erez--Barcel\'o--Marinkovi\'c have shown that transformers are Turing complete if we allow chain of thought (CoT). When CoT is not allowed, the general expectation is that not every total computable function can be simulated by transformers, but as far as we know, this has not been proved in general. We prove that transformers with real weights, arbitrary positional encoding, and softmax attention, cannot represent every total computable function from words on a finite alphabet to $\{0,1\}$. In fact, we prove a general incompleteness criterion applicable to several architectures.
\end{abstract}

\section{Introduction}
It is by now a classical result that transformers, \emph{operating with chain of thought (CoT)}, are Turing-complete. It was first established by  
\cite{PerezBarceloMarinkovic} for the initial encoder-decoder architecture of transformers due to~\cite{Vaswanietal}, assuming hard attention. For soft-attention transformers and the decoder-only architecture, predominantly used in practice these days, Turing completeness was established only recently by~\cite{JiangHahnZetzscheLin}.

Can transformers \emph{without} CoT compute all total Turing computable functions? It is widely believed that they cannot -- indeed, how would a one-shot computation of a constant number of transformer layers simulate an arbitrarily long computation of a Turing machine?  However, such an impossibility result has never been rigorously proved in general, specifically for transformers that can perform infinite-precision computations with real numbers and use arbitrarily complex positional encodings.  Some results in that direction are available, but they impose restrictive assumptions on the transformer architecture \citep{Hahn,MerrillSabharwal}.

\cite{kozachinskiy2026strassen} developed a split-VC method, based on \emph{VC dimension}, to show lower bounds against infinite-precision 1-layer softmax transformers. However, it is not apparent how to extend this method to multi-layer transformers, although recently~\cite{kozachinskiy2026indexing} have extended it for the multi-layer case for other architectures like RNNs, SSMs, and linear-attention transformers. At the same time,~\cite{chen2025theoretical} were able to show lower bounds against softmax transformers of any depth for polynomial-time computable languages, but their model assumes $n^{o(1)}$ bits of precision on inputs of length $n$ (and, very importantly, the causal masking). In fact,~\cite{kozachinskiy2026indexing} state that lower bounds for multi-layer infinite-precision transformers are open.

Very recently,~\cite{Dooleyetal} established polynomial upper bounds on the VC-dimension of infinite-precision softmax transformers. They deduce that there exist permutation-invariant languages over a 6-letter alphabet that are not doable by such transformers. However, as they point out in their Section 4.1, languages excluded by their argument are not necessarily computable. 

As an application of Theorem \ref{ThmMain} below,  we show that softmax real-valued infinite-precision transformers (in a very general sense) -- without CoT -- are unable to produce all total computable functions. This uses Schanuel's conjecture from Transcendental Number Theory, recently proved by \cite{OAI}.

\section{Results}

Let $\Sigma$ be a finite vocabulary containing the symbols $0$ and $1$, thus, $\#\Sigma \ge 2$. We will consider the following natural problem about next-token-predictors:
\begin{problem} Consider $\Gcal$ a collection of functions $\phi:\Sigma^*\to \Sigma$. Does $\Gcal$ contain all the total computable functions from $\Sigma^*$ to $\Sigma$?
\end{problem}
Here \emph{we do not allow chain of thought}, that is, the next token is computed at once, not after some iteration of the next-token-predictor. We prove a criterion which is a bit technical but, nevertheless, has the right level of generality as to be applicable in cases of interest such as transformers.

For each $n\ge 1$ we define $\Fcal_n$ as the set of all functions $f:\Sigma^n\to \{0,1\}$. Note that there is a canonical bijection between $\Fcal_n$ and $\Pcal(\Sigma^n)$.

\begin{theorem}[Incompleteness test]\label{ThmMain} Let $\Gcal$ be a collection of functions $\phi:\Sigma^*\to \{0,1\}$. Let $\Gcal_1,\Gcal_2,...$ be a collection of subsets of $\Gcal$ that covers $\Gcal$, namely, $\Gcal=\cup_{k\ge 1}\Gcal_k$.

For each $k$ and $n$ define the restriction map
$$
\rho_{k,n} : \Gcal_k \to \Fcal_n,\quad \phi\mapsto \phi|_{\Sigma^n}
$$
and let $\Rcal_{k,n}\subseteq \Fcal_n$ be its image. Let us assume the following two conditions:
\begin{itemize}
\item[(i)] There is a computable sequence $(n_k)_k$ such that for each $k$ and each $n\ge n_k$, the map $\rho_{k,n}$ is not surjective (that is, $\Rcal_{k,n}\ne \Fcal_n$), and
\item[(ii)] There is an algorithm that given $k$ and $n$ computes $\Rcal_{k,n}$ in $\Fcal_n$.
\end{itemize}
Then $\Gcal$ does not contain all total computable functions $\phi:\Sigma^*\to\{0,1\}$.
\end{theorem}



We now formulate our main result.

\begin{theorem}\label{Thmexp} There is a Turing-computable function $\phi:\Sigma^*\to \{0,1\}$ which, without using CoT, is not computable by any softmax transformer with real weights and arbitrary positional encoding (see Section \ref{SecTransformer} for the precise definition of transformer used here).
\end{theorem}

We can also get a satisfactory result for variations of the transformer architecture, for instance, average-hardmax attention, which highlights the need for CoT in the Turing-completeness result of~\cite{PerezBarceloMarinkovic}:

\begin{theorem}\label{Thmlin}  There is a Turing-computable function $\phi:\Sigma^*\to \{0,1\}$ which, without using CoT, is not computable by any average-hardmax attention transformer.
\end{theorem}

In fact, these results are special cases of Theorem \ref{ThmMainApp} which gives analogous results for other architectures, for instance, transformers with sigmoid activation functions and transformers with the exponential function replaced by a fixed positive polynomial. 

As softmax transformers are our main focus, this case deserves a precise treatment which is given in Section \ref{SecTransformer}. After this description, it should be clear how the other architectures fit into Theorem \ref{ThmMainApp}.


\section{Preliminaries}


\subsection{Schanuel's conjecture} \label{SecSchanuel}

We recall Schanuel's conjecture. 

\begin{conjecture} If $z_1,\ldots,z_n\in \C$ are linearly independent over $\Q$, then
$$
{\rm trdeg}_{\Q}\Q(z_1,\ldots,z_n,e^{z_1},\ldots,e^{z_n})\geq n.
$$
\end{conjecture}
This conjecture is central in transcendental number theory. It implies, for instance, that $\pi$ and $e$ are algebraically independent. See \cite{MurtyRath} for further discussion on this matter.

We will use Schanuel's conjecture only through the following consequence due to Macintyre and Wilkie.
Let
$$
\R_{\exp}=(\R;0,1,+,-,\cdot,<,\exp)
$$
be the ordered real field expanded by the exponential function. 

\begin{theorem}[\cite{MacintyreWilkie}] Assuming Schanuel's conjecture (in fact, its restriction to real numbers suffices), the first-order theory of $\R_{\exp}$ is decidable. That is, there is an algorithm which, given a first-order sentence in the language of ordered rings with exponentiation, decides whether or not it holds in $\R_{\exp}$.
\end{theorem}

The current status of Schanuel's conjecture is that it was recently proved by \cite{OAI}. Thus, the previous theorem is unconditional: now we know that the first-order theory of $\R_{\exp}$ is decidable.


\subsection{VC-dimension}

Let $X$ be a set and let $\Fcal$ be a collection of functions $f:X\to\{0,1\}$. A finite set $S\subseteq X$ is said to be \emph{shattered} by $\Fcal$ if
$$
\{f|_S:f\in\mathcal F\}=\{0,1\}^S.
$$
The \emph{VC-dimension} of $\Fcal$, denoted by ${\rm VCdim}(\Fcal)$, is the largest cardinality of a set shattered by $\Fcal$, or $\infty$ if sets of arbitrarily large finite cardinality are shattered. See \cite{VapnikChervonenkis1971} and, for a textbook treatment, \cite{AnthonyBartlett}.

We will use the following immediate consequence of the definition: if $X$ is finite and
$$
{\rm VCdim}(\Fcal)<\# X,
$$
then $\{f|_X:f\in\Fcal\}\neq\{0,1\}^X$.


\subsection{Softmax transformers} \label{SecTransformer}

We consider transformers with finitely many layers and attention heads, fixed hidden dimensions, and arbitrary real weights. Layers consist of multihead attention, affine maps, residual connections, and position-wise feedforward networks with ReLU activation, as in \citep{Vaswanietal}. Layer normalization with a fixed positive algebraic stabilizer $\delta>0$ is also allowed. All architectural dimensions are independent of the input length.

If $E: \Sigma \to \R^d$ is the embedding function, we allow positional encodings $E(w_j) +\pi_j$ where $\pi_1,\pi_2,...\in\R^d$ are positional vectors independent of $w_j\in \Sigma$. Furthermore, we allow positional information in the attention logits as follows. Suppressing layer and head indices, let $q_i,k_j\in\R^d$ and $v_j$ be the query, key, and value vectors, obtained by affine maps from the corresponding hidden vectors. Fix a degree bound $D$. The logits have the form
$$
s_{ij} = \sum_{\substack{\alpha,\beta\in\N_0^d\\ |\alpha|+|\beta|\le D}} \eta_{ij,\alpha,\beta}\,q_i^\alpha k_j^\beta,
$$
where $\alpha,\beta$ are multi-indices and the coefficients $\eta_{ij,\alpha,\beta}$ are arbitrary real numbers. Their number per position pair is fixed. The coefficient arrays may differ between layers and heads, but are independent of inputs and input lengths. No computability assumption is imposed on these variables.

The attention output at position $i$ is
$$
\sum_{j\in [i]} \frac{\exp(s_{ij})}{\sum_{u\in [i]}\exp(s_{iu})}v_j,
$$
where $[i]=\{1,\ldots,i\}$.

This includes ordinary scaled dot-product attention, for which $s_{ij}=d^{-1/2}q_i^T k_j$. It also includes sinusoidal PE as well as rotary PE~\citep{RoPE}; let us explain the latter. If $R_i$ is the rotation assigned to position $i$, then
$$
s_{ij} = d^{-1/2}(R_iq_i)^\top(R_jk_j) = d^{-1/2}q_i^T R_i^T R_jk_j,
$$
which is a polynomial of degree two in the query and key coordinates, with coefficients depending only on $i,j$. Note that the entries of the RoPE matrix are treated as real parameters of the transformer architecture.

Input symbols are mapped to real vectors by a word embedding. A final affine map and threshold at the last position produce the Boolean output. Computation uses a single forward pass, without intermediate token generation.


\section{VC-dimension bounds}


\subsection{The Anthony--Bartlett version of the Karpinski--Macintyre bound}
\begin{theorem}\label{ThmVC} Let $p,m,t\ge 1$, let $h:\R^p\times\R^m\to\{0,1\}$, and set
$$
H=\{x\mapsto h(a,x):a\in\R^p\}.
$$
Suppose $h$ is computed in at most $t$ scalar operations using arithmetic operations $+,-,\times,\div $, exponentiation, positive square roots, comparisons, and conditional branches. Assume that, after fixing the branch outcomes, every resulting straight-line computation is defined on all of $\R^p\times\R^m$, with nonzero divisors and strictly positive square-root arguments. Then
$$
{\rm VCdim}(H)\le Cp^2t^2
$$
for an effectively computable absolute constant $C$.
\end{theorem}

\begin{proof} This is essentially Theorem 8.14 in \cite{AnthonyBartlett} with square roots included (which in turn is based on \cite{KarpinskiMacintyre}). In its intermediate-variable construction, a square-root step $v=\sqrt{u}$ is determined by
$$
e^{2z}-u=0,\qquad v-e^z=0.
$$
For $u>0$, these equations determine $(z,v)$ uniquely, and their Jacobian determinant with respect to $(z,v)$ is $2u>0$. Thus the lifting preserves connected components and regularity of level-set intersections, as required in Theorem 7.13 in \cite{AnthonyBartlett}.

For an intersection of at most $p$ comparison level sets, lifting the computations introduces $O(pt)$ variables and exponential terms. The defining equations have bounded degree in the variables and exponentials of linear forms. Lemma 8.15 in \cite{AnthonyBartlett} therefore gives a component bound $B$ satisfying
$$
\log B=O(p^2t^2).
$$
The unfolded computation tree contains $2^{O(t)}$ comparison predicates. Applying Theorem 7.6 of \cite{AnthonyBartlett}, exactly as in the proof of Theorem 8.14 of \cite{AnthonyBartlett}, yields the asserted bound. All bounds are effective.
\end{proof}


\subsection{A VC-dimension bound for Boolean functions}

\begin{theorem}\label{ThmVCgeneral} Fix a finite alphabet $\Sigma$ with $\#\Sigma \ge 2$ and an architecture $A$ defining a Boolean function on $\Sigma^*$ in the following way: there is an embedding function $E:\Sigma \to \R^d$ and after this point $A$ is given by an algorithm that uses operations from
$$
+,-,\times, \div,\exp(x),\sqrt{x},\mbox{ comparisons, branches.}
$$ 
Assume that every computation obtained by fixing branch outcomes is defined on the entire real input and parameter space.

For every $n$ let $p(n)$ and $t(n)$ be the number of real parameters and the number of operations used by $A$ acting on $\Sigma^n$, and assume that there are effectively computable constants $M,c>0$ (possibly depending on $A$) with
$$
p(n),t(n) \le Mn^c\qquad \mbox{ for each }n.
$$
Let $\Bcal_A$ be the class of Boolean functions on $\Sigma^*$ computed by $A$, allowing arbitrary real parameters. For $n\ge1$, set
$$
\Bcal_{A,n}=\{f|_{\Sigma^n}:f\in\Bcal_A\}.
$$
There is an effectively computable constant $C_A$ such that
$$
{\rm VCdim}(\Bcal_{A,n})\le C_A n^{4c} \qquad(n\ge1).
$$
\end{theorem}

\begin{proof} From Theorem \ref{ThmVC} we have
$$
{\rm VCdim}(\Bcal_{A,n}) \le C\cdot p(n)^2t(n)^2 \le CM^4 n^{4c}.
$$
\end{proof}


\section{Proof of the results}

\begin{proof}[Proof of Theorem \ref{ThmMain}] We may assume that $n_1<n_2<...$ keeping the condition that the sequence be computable. We will define a certain total computable function
$$
\psi: \Sigma^*\to \{0,1\}
$$
and then we will check $\psi\notin \Gcal$.

Let $\Omega=\{(k,n) : n\ge n_k \}\subseteq \N^2$. By (i) this set is decidable and by (i) and (ii) there is a computable function
$$
\theta : \Omega \to \cup_{n\ge 1} \Fcal_n
$$
satisfying that for all $(k,n)\in \Omega$
\begin{equation}\label{EqnTheta}
\theta_{k,n}\in\Fcal_n - \Rcal_{k,n}.
\end{equation}
Define $t:\N\to\N$ as follows: for $n\in\N$ bigger than or equal to $n_1$, the integer $t(n)$ is the largest $k$ with $n_k\le n$. Then $t$ is total computable.

Finally, define $\psi:\Sigma^*\to \{0,1\}$ by the following formula for each $n\ge n_1$:
$$
\psi|_{\Sigma^n}  := \theta_{t(n),n} : \Sigma^n\to \{0,1\},
$$ 
and $\psi(w)=0$ on shorter words $w$. 

As the length $\ell : \Sigma^*\to \N$ is total computable, the function $\psi$ is total computable, namely
$$
\psi(w)=\theta_{t(\ell(w)),\ell(w)}(w).
$$
We claim that $\psi\notin \Gcal$. For otherwise, there is some $k$ such that $\psi \in \Gcal_k$, then, as $t(n_k)=k$ we have
$$
\theta_{k,n_k} = \psi|_{\Sigma^{n_k}} = \rho_{k,n_k} (\psi) \in \Rcal_{k,n_k}
$$
where the first equality holds by definition of $\psi$. The last membership contradicts \eqref{EqnTheta}.
\end{proof}

\begin{theorem}\label{ThmMainApp} Fix a finite alphabet $\Sigma$ with $\#\Sigma \ge 2$ and a computable family of architectures $A_1,A_2,...$ defining a Boolean function on $\Sigma^*$ in the following way: there is an embedding function $E:\Sigma \to \R^d$ and after this point $A_k$ is given by an algorithm that uses operations from
$$
+,-,\times, \div,\exp(x),\sqrt{x},\mbox{ comparisons, branches.}
$$ 
Furthermore, assume that all fixed constants appearing in this computation which do not come from real parameters, are real algebraic numbers. Assume also that every computation obtained by fixing branch outcomes is defined on the entire real input and parameter space.

For every $k,n$ let $p_k(n)$ and $t_k(n)$ be the number of real parameters and the number of operations used by $A_k$ acting on $\Sigma^n$, and assume that there are effectively computable constants $M_k,c_k>0$ (possibly depending on $A_k$) with
$$
p_k(n),t_k(n) \le M_kn^{c_k}\qquad \mbox{ for each }n.
$$
Then there is a computable function $\phi : \Sigma^*\to\{0,1\}$ which does not belong to the class of Boolean functions determined by $\bigcup_kA_k$.
\end{theorem}
\begin{proof}
Let $\Gcal$ be the collection of Boolean functions on $\Sigma^*$ determined by $\bigcup_kA_k$. Let $\Gcal_k= \Bcal_{A_k}$, then the $\Gcal_k$ cover $\Gcal$. In the notation of Theorem \ref{ThmMain} we get 
$$
\Rcal_{k,n} = \Bcal_{A_k,n}:= \{ f |_{\Sigma^n} : f\in \Bcal_{A_k}\}.
$$
 By Theorem \ref{ThmVCgeneral} we get
$$
{\rm VCdim}(\Rcal_{k,n}) = O_k(n^{4c_k}).
$$ 
Let us apply Theorem \ref{ThmMain}. Condition (i) holds by this VC-dimension bound because ${\rm VCdim}(\Fcal_{n}) = (\#\Sigma)^n \ge 2^n$; note that the required sequence $n_1,n_2,...$ is computable because the bound from Theorem \ref{ThmVCgeneral} is effective. On the other hand, condition (ii) holds: thanks to Tarski's decidability theorem for the ordered field $\R$ cf. \cite{Tarski} if the exponential is not used, and by decidability of $\R_{\exp}$ (a consequence of the now proved Schanuel's conjecture, see Section \ref{SecSchanuel}) if the exponential is used. 
\end{proof}

\begin{proof}[Proof of Theorem \ref{Thmexp}] Enumerate all transformer architectures as $A_1,A_2,...$ as defined in \ref{SecTransformer}. Now one can apply Theorem \ref{ThmMainApp}. 
\end{proof}

\begin{proof}[Proof of Theorem \ref{Thmlin}] This argument is very much the same as for Theorem \ref{Thmexp} with the following difference: the exponential function is not used.
\end{proof}


\section{AI disclosure}

Frontier AI models were used to help writing up the manuscript and for proofreading. The ideas and results in the paper are entirely due to the authors.


\section{Acknowledgments}

All three authors are supported  by the National Center
for Artificial Intelligence CENIA FB210017, Basal ANID. 
H.P.~was supported by ANID Fondecyt Regular grant 1230507 from Chile. A.K.~was supported by ANID Fondecyt Iniciación grant 11250060. The results of this paper were presented by H.P.~in March 2026 at the workshop \emph{Wallenberg Advanced Scientific Forum on the theme ``Foundations of NeuroSymbolic Artificial Intelligence''} and we thank the audience for feedback.

\end{document}